\documentclass[aps,prd,reprint,superscriptaddress,nofootinbib,floatfix,amsmath,amssymb]{revtex4-2}

\usepackage{graphicx}
\usepackage{tikz}
\usetikzlibrary{arrows.meta}
\usepackage{hyperref}

\hypersetup{
  colorlinks=true,
  citecolor=blue,
  linkcolor=blue,
  urlcolor=blue,
  pdftitle={Numerical Initial Data for all Quasicircular spinless Binary Black Holes with Physics-Informed Proper Orthogonal Decomposition Deep Operator Networks},
  pdfauthor={Yu-Chen Zhou, Hao Ma, Zhoujian Cao, Tailin Wu, Felix M. Heinze}
}

\graphicspath{{figures/}}
\makeatletter
\newif\ifin@fm@footnotes
\let\orig@fnsymbol\@fnsymbol
\def\@fnsymbol#1{%
  \ifin@fm@footnotes
    \orig@fnsymbol{\numexpr#1+1\relax}%
  \else
    \ifcase\numexpr#1\relax
      \or \ensuremath{\ast},\,\ensuremath{\dagger}%
      \or \ensuremath{\ast},\,\ensuremath{\ddagger}%
      \else \orig@fnsymbol{\numexpr#1+1\relax}%
    \fi
  \fi
}
\let\orig@frontmatter@footnote@produce\frontmatter@footnote@produce
\def\frontmatter@footnote@produce{%
  \in@fm@footnotestrue
  \present@FM@footnote{0}{These authors contributed equally to this work.}%
  \orig@frontmatter@footnote@produce
  \in@fm@footnotesfalse
}
\makeatother
\newcommand{\HIAS}{School of Fundamental Physics and Mathematical Sciences, Hangzhou Institute for Advanced Study, UCAS, Hangzhou 310024, China}
\newcommand{\WestAI}{Department of Artificial Intelligence, School of Engineering, Westlake University, Hangzhou 310030, China}
\newcommand{\LP}{\mathcal{L}}

\begin{document}

\title{Numerical Initial Data for all Quasicircular spinless Binary Black Holes with Physics-Informed Proper Orthogonal Decomposition Deep Operator Networks}

\author{Yu-Chen Zhou}\email[Contact author: ]{yczhou@ucas.ac.cn}
\affiliation{\HIAS}
\affiliation{\WestAI}

\author{Hao Ma}\email[Contact author: ]{mahao@westlake.edu.cn}
\affiliation{Department of Astronomy, Westlake University, Hangzhou 310030, China}

\author{Zhoujian Cao}\email[Contact author: ]{zjcao@bnu.edu.cn}
\affiliation{\HIAS}
\affiliation{Institute for Frontiers in Astronomy and Astrophysics, Beijing Normal University, Beijing 102206, China}
\affiliation{School of Physics and Astronomy, Beijing Normal University, Beijing 100875, China}

\author{Tailin Wu}\email[Contact author: ]{wutailin@westlake.edu.cn}
\affiliation{\WestAI}

\author{Felix M. Heinze}
\affiliation{Friedrich-Schiller-Universit\"at Jena, Theoretisch Physikalisches Institut, 07743 Jena, Germany}
\affiliation{School of Physics and Astronomy, Beijing Normal University, Beijing 100875, China}

\date{\today}

\begin{abstract}
Numerical relativity simulations of binary black hole (BBH) mergers require accurate initial data satisfying the Hamiltonian constraint equations. Solving these nonlinear equations with traditional methods becomes very costly when encountering extreme mass ratios. We construct numerical initial data for spinless quasicircular binary black hole systems using a Physics-Informed Proper Orthogonal Decomposition Deep Operator Network (PI-POD-DeepONet) with mass ratio as an input of the network. In the construction process, we apply POD to lower-mass-ratio solutions obtained by traditional methods to extract effective modes as the basis of the neural operator, and then train the network via the equation residual. We find that the neural operator trains on a single GPU within minutes, whereas traditional methods require more than $10$ days for a single extreme-mass-ratio solution. After training, our model accurately predicts solutions for unseen mass ratios in the training range and extrapolates well beyond it, achieving relative $L_2$ errors (L2RE) at the $10^{-4}$ level. In the infinite-mass-ratio limit, our predictions near the secondary black hole agree closely with the asymptotic solution. Our results demonstrate that a small number of basis modes from lower mass ratios, combined with a neural network, can accurately generate solutions at extreme mass ratios, offering a fast and scalable framework for BBH initial-data construction across general binary parameters.
\end{abstract}

\maketitle

\section{Introduction}
Numerical relativity (NR) has achieved great success in simulating compact binary coalescences (CBCs), including binary black holes (BBHs)~\cite{Pretorius:2005gq, Campanelli:2005dd, Baker:2005vv}, binary neutron stars (BNSs)~\cite{Shibata:1999wm,Shibata:2005ss}, and black hole--neutron star (BHNS) systems~\cite{Shibata:2006ks,Etienne:2007jg}, providing essential waveform templates for ground-based gravitational-wave detections by LIGO, Virgo, and KAGRA~\cite{LIGOScientific:2016aoc,LIGOScientific:2017vwq,LIGOScientific:2021qlt}. Future space-based gravitational-wave detectors, such as LISA, Taiji, and TianQin~\cite{LISA:2017pwj,LISA:2024hlh,Hu:2017mde,TianQin:2015yph}, will target intermediate-mass-ratio inspirals (IMRIs) and extreme-mass-ratio inspirals (EMRIs)~\cite{Babak:2017tow,LISA:2022yao}. However, simulating such high-mass-ratio systems with traditional NR methods is extremely difficult due to the large separation of spatial and temporal scales. So far, full NR evolutions have reached only $q = 128$ for quasicircular inspirals~\cite{Lousto:2020tnb} and $q = 1024$ for head-on collisions~\cite{Lousto:2022hoq}, which remain orders of magnitude away from the EMRI regime.

In recent years, neural networks have proven useful across many areas of physics~\cite{Carleo:2019ptp}. For example, deep learning has been widely applied to signal detection and fast parameter estimation in gravitational-wave astronomy~\cite{George:2017pmj,Gabbard:2017lja,Dax:2021tsq}. For solving partial differential equations (PDEs), physics-informed neural networks (PINNs)~\cite{Raissi:2017zsi} embed the governing equations into the loss function and have been used in a variety of physical problems, see Refs.~\cite{karniadakis2021physics,Luna:2022rql,Luna:2024spo,Stefanou:2023jxk}. In our previous work, we applied PINNs to solve the Hamiltonian constraint equation for BBH systems~\cite{Zhou:2026haz}, achieving relative $L_2$ errors around the $10^{-2}$ level for different configurations. Subsequent studies further explored PINNs in NR, including constructing puncture initial data for comparable-mass BBHs~\cite{Assumpcao:2026ygz,Ugail:2026rdx}, simulating spherically symmetric puncture evolutions~\cite{Shukla:2026fhq}, and learning families of equilibrium solutions for boson stars~\cite{Liu:2026nve}. However, standard PINNs usually learn a single solution function, so the network needs to be retrained for each new configuration. To solve the equations over a continuous parameter space at once, neural operator methods are used in the current paper.

Neural operators learn the mapping from physical parameters or input functions directly to the corresponding PDE solutions~\cite{kovachki2023neural}. Representative architectures include the Fourier neural operator (FNO)~\cite{DBLP:conf/iclr/LiKALBSA21,li2023fourier,li2024physics}, which parameterizes integral kernels in Fourier space on regular grids, and DeepONet~\cite{lu2021learning,cai2021deepm,goswami2022physics}, which decomposes the solution into a branch network encoding parameters and a trunk network representing spatial basis functions. While the trunk network in standard DeepONet learns these spatial basis functions directly during training, one can also choose a fixed set of spatial basis modes in advance. One widely used approach is POD-DeepONet~\cite{lu2022comprehensive}, which extracts orthogonal basis modes via proper orthogonal decomposition (POD) and trains only the branch network to predict the corresponding modal coefficients. De~Ceuster and Li~\cite{DeCeuster:2026pmp} constructed quasicircular initial data for spinning BBHs with $1 \leq q \leq 3$ by interpolating POD coefficients on a sparse grid in parameter space and refining the reconstructed solutions through Newton iterations.

In this work, we use a physics-informed POD-DeepONet (PI-POD-DeepONet), combining POD-DeepONet with physics-informed training~\cite{wang2021learning}, to solve the Hamiltonian constraint equations for spinless quasicircular BBH initial data of all mass ratios. Extending neural operators to extreme mass ratios faces two main difficulties. First, as $q$ increases, the strong-field region around the secondary black hole shrinks dramatically, so fixed physical coordinates cannot align the solution structure across different mass ratios. Second, the magnitude of the equation residual varies by many orders of magnitude both across the mass-ratio range and between the puncture regions and the far field, which makes direct equation-residual training unstable.

To address both difficulties, we apply POD to lower-mass-ratio solutions from \texttt{TwoPunctures}~\cite{Ansorg:2004ds} on a mass-adapted coordinate grid and use the resulting basis modes as the fixed trunk network. During training, we use this adapted grid together with a normalized equation residual to resolve the shrinking strong-field structure across mass ratios and stabilize optimization across both parameter and spatial scales.

The structure of this paper is as follows. In Sec.~\ref{sec:method}, we present our methodology, including the Hamiltonian constraint equations, the mass-adapted coordinate transformation, the offline POD basis, and the training scheme. In Sec.~\ref{sec:results}, we present our numerical results and compare our predictions against \texttt{TwoPunctures} solutions. We also compare our predictions with the asymptotic solution as $q\to\infty$. Finally, in Sec.~\ref{sec:discussion}, we summarize our main conclusions.

\section{Methodology}\label{sec:method}

\subsection{Problem setup}
Following our previous work~\cite{Zhou:2026haz}, we work in geometrized units ($G = c = 1$) and adopt the conformally flat ($\gamma_{ij} = \psi^4 f_{ij}$) and maximal slicing ($K = 0$) conditions. For a nonspinning BBH system, the conformal extrinsic curvature $\bar{K}^{ij} = \psi^{10} K^{ij}$ is given by the Bowen--York solution~\cite{Bowen:1980yu},
\begin{equation}
  \bar{K}^{ij} = \sum_{n=1,2} \frac{3}{2r_n^3}\left[r_n^i P_n^j + r_n^j P_n^i - \left(\delta^{ij} - \frac{r_n^i r_n^j}{r_n^2}\right) P_{n,k} r_n^k\right],
  \label{eq:bowen_york}
\end{equation}
where $n \in \{1, 2\}$ denotes the primary and secondary black holes at positions $\mathbf{x}_n$, $\mathbf{r}_n = \mathbf{x} - \mathbf{x}_n$, $r_n = \|\mathbf{r}_n\|$, and $\mathbf{P}_n$ is the linear momentum of puncture $n$. Following the puncture method~\cite{Brandt:1997tf}, the conformal factor $\psi$ is decomposed into a singular analytical part with bare masses $m_n$ and a regular correction $u$,
\begin{equation}
  \psi = 1 + \sum_{n=1,2} \frac{m_n}{2r_n} + u,
  \label{eq:psi_split}
\end{equation}
with $u \to 0$ as $r \to \infty$. Substituting Eq.~\eqref{eq:psi_split} into the Hamiltonian constraint yields
\begin{equation}
  R[u] = \Delta u + \frac{1}{8}\psi^{-7}\bar{K}_{ij}\bar{K}^{ij} = 0.
  \label{eq:constraint}
\end{equation}

We fix the total target Arnowitt--Deser--Misner (ADM) mass to $M = M_1 + M_2 = 1$, so a given mass ratio $q = M_1 / M_2 \geq 1$ determines the component target masses as
\begin{equation}
  M_1 = \frac{q}{1+q},\qquad M_2 = \frac{1}{1+q}.
  \label{eq:target_masses}
\end{equation}
We place the primary black hole at $\mathbf{x}_1 = (-5,0,0)$ and the secondary black hole at $\mathbf{x}_2 = (5,0,0)$ on the $x$-axis, and obtain their quasicircular linear momenta $\mathbf{P}_2 = (-|P_r|, |P_t|, 0) = -\mathbf{P}_1$ directly from \texttt{NRPyPN}~\cite{Habib:2020dba,NRPyPN}, which defines a one-parameter BBH initial-data family indexed solely by $q$.

\subsection{Construction of the POD trunk}\label{sec:pod}
We construct the trunk of our PI-POD-DeepONet by applying proper orthogonal decomposition (POD) to $129$ lower-mass-ratio solutions generated by \texttt{TwoPunctures}~\cite{Ansorg:2004ds} with the resolution of $180 \times 180 \times 12$, where the mass ratios of the solutions are chosen as
\begin{equation}
  q_i = q_{\max}^{\,1 - (1 - i/128)^2}, \qquad i = 0, 1, \dots, 128,
  \label{eq:lowq_grid}
\end{equation}
with $q_{\max} \approx 20{,}000$ determined by setting the minimum symmetric mass ratio $\eta = q/(1+q)^2$ to $\eta_{\min} = 5 \times 10^{-5}$.

In the \texttt{TwoPunctures} code~\cite{Ansorg:2004ds}, the computational domain is parameterized by compactified coordinates $(A, B, \varphi) \in [-1, 1]^2 \times [0, 2\pi)$, where the secondary and primary blackholes are located at $(A, B) = (-1, -1)$ and $(-1, 1)$, respectively. In these coordinates, the resolution around the secondary black hole decreases as the mass ratio $q$ increases. To alleviate this problem, we introduce reference coordinates 
$(\widetilde{A}, \widetilde{B}, \varphi) \in [-1, 1]^2 \times [0, 2\pi)$ 
and discretize them on the same $180 \times 180 \times 12$ 
reference grid used by \texttt{TwoPunctures}. For each mass ratio $q$, 
these reference grid coordinates 
$\widetilde{X} \in \{\widetilde{A}, \widetilde{B}\}$ 
correspond to the \texttt{TwoPunctures} coordinates 
$X \in \{A, B\}$ via
\begin{equation}
  X = 2\frac{k s}{1 - s + k s} - 1,
  \qquad s = \frac{1 + \widetilde{X}}{2},
  \qquad k = \sqrt{\frac{2}{1+q}},
  \label{eq:odds}
\end{equation}
while $\varphi$ is unchanged, concentrating the corresponding 
grid points toward the secondary black hole as $q$ increases.

Physically when $q=\infty$, the system becomes a single black hole and consequentially $u=0$. But as noted by \cite{Ansorg:2004ds}, this physical solution is not the limit of the solutions of (\ref{eq:constraint}). Instead, as shown in Sec.~VI of~\cite{Ansorg:2004ds}, $u$ tends to zero at any fixed $r_2>0$ and remains finite at $r_2=0$ as $q\to\infty$. To account for this limit behavior, we define a rescaled field $h_i$ using an analytical amplitude $a(q, \mathbf{x})$,
\begin{equation}
  h_i(\widetilde{A}, \widetilde{B}, \varphi) = \frac{u(q_i, \mathbf{x})}{a(q_i, \mathbf{x})},\qquad a(q, \mathbf{x}) = \frac{M_2}{\sqrt{M_2^2 + r_2^2}},
  \label{eq:amp}
\end{equation}
which automatically enforces the $1/r$ falloff of $u = a h$ at spatial infinity. At fixed $r_2$, we also have
\begin{equation}
  \lim_{q\to\infty}a(q,\mathbf{x})
  =\begin{cases}
     0, & r_2\ne 0,\\[2pt]
     1, & r_2=0.
   \end{cases}
  \label{eq:amplitude_limit}
\end{equation}
For bounded $h$, our choice of $a$ automatically enforces the limit behavior of $u$ as $q\to\infty$.

Finally, we normalize each $h_i$ by its Euclidean norm $\|h_i\|_2$ and perform a singular value decomposition (SVD).

The SVD process yields $129$ orthonormal modes $\phi_m$ together with their corresponding singular values $\sigma_m$ ($\sigma_1 \ge \sigma_2 \ge \dots \ge \sigma_{129} \ge 0$). To truncate the POD basis, we introduce the relative root-mean-square projection error,
\begin{equation}
  \varepsilon(R) = \sqrt{\frac{\sum_{m=R+1}^{129} \sigma_m^2}{\sum_{m=1}^{129} \sigma_m^2}}.
  \label{eq:pod_trunc}
\end{equation}
Requiring $\varepsilon(R) < 10^{-6}$ leads us to retain the leading $R = 47$ orthonormal modes $\Phi = (\phi_1, \dots, \phi_{47})$. These $47$ POD modes are frozen as the trunk of our neural operator, as described in the next subsection.

\subsection{Architecture of PI-POD-DeepONet}

\begin{figure}[t]
  \centering
  \includegraphics{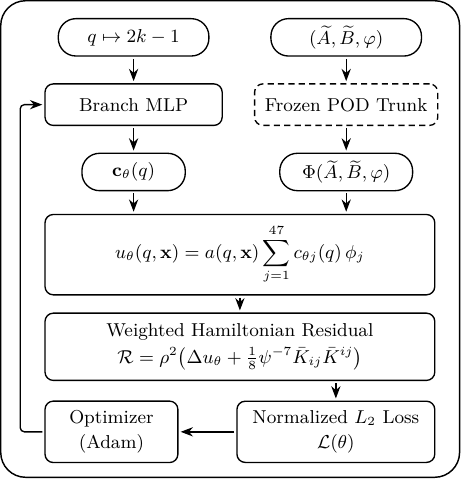}
  \caption{Schematic overview of our PI-POD-DeepONet framework for solving the Hamiltonian constraint equation. The mass ratio $q$ is rescaled to $2k - 1$ with $k = \sqrt{2/(1+q)}$ and passed through a trainable branch MLP to predict the $47$ modal coefficients $\mathbf{c}_\theta(q)$, which are combined with the $47$ frozen POD trunk modes $\Phi(\widetilde{A}, \widetilde{B}, \varphi)$ and the amplitude factor $a(q, \mathbf{x})$ to produce $u_\theta$. The branch network is trained via the weighted Hamiltonian residual $\mathcal{R}$ by minimizing the normalized weighted $L_2$ loss $\LP(\theta)$.}
  \label{fig:architecture}
\end{figure}

A standard DeepONet~\cite{lu2021learning} consists of two sub-networks: a branch network and a trunk network. The branch network encodes the input parameters or functions into a set of expansion coefficients, while the trunk network takes the spatial coordinates as input and outputs a set of spatial basis functions. The target solution is then obtained as the inner product of the branch and trunk outputs.

In POD-DeepONet~\cite{lu2022comprehensive}, the trainable trunk network is replaced by a fixed set of POD basis modes, so that only the branch network needs to be trained. In our PI-POD-DeepONet, we use the $47$ frozen POD modes $\Phi = (\phi_1, \dots, \phi_{47})$ constructed in Sec.~\ref{sec:pod} as the trunk network, and train only the branch network to predict the $47$ modal coefficients $\mathbf{c}_\theta(q) = (c_{\theta 1}(q), \dots, c_{\theta,47}(q))$ for a given mass ratio $q$. Multiplying back the analytical amplitude factor $a(q, \mathbf{x})$, the predicted solution is
\begin{equation}
  u_\theta(q, \mathbf{x}) = a(q, \mathbf{x}) \sum_{j=1}^{47} c_{\theta j}(q)\,\phi_j(\widetilde{A}, \widetilde{B}, \varphi).
  \label{eq:model}
\end{equation}
We train the branch network with a physics-informed loss based on the Hamiltonian constraint, which is introduced in the next subsection.

\begin{figure*}[!t]
\centering
\begin{minipage}{0.75\textwidth}
\centering
\includegraphics{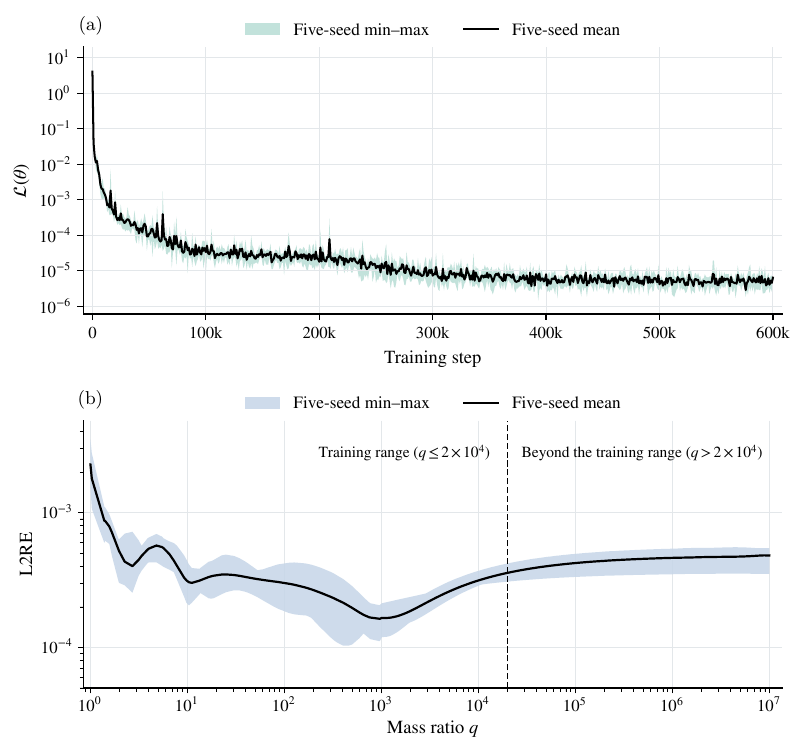}
\end{minipage}
\caption{(a) Evolution of the normalized weighted $L_2$ loss $\LP(\theta)$ over $600000$ Adam steps across $5$ independent random seeds, recorded at step $1$ and every $1{,}000$ steps thereafter. (b) L2RE as a function of mass ratio $q$ at $600000$ steps across all $200$ independent test configurations spanning $1 < q \leq 10^7$, where the vertical dashed line marks the upper limit of the training range. In both panels, the solid curve shows the five-seed mean and the shaded band shows the minimum--maximum range.}\label{fig:training_and_errors}
\end{figure*}

\begin{figure*}[!t]
\centering
\includegraphics[trim=0 0 0 9bp,clip,width=0.85\textwidth]{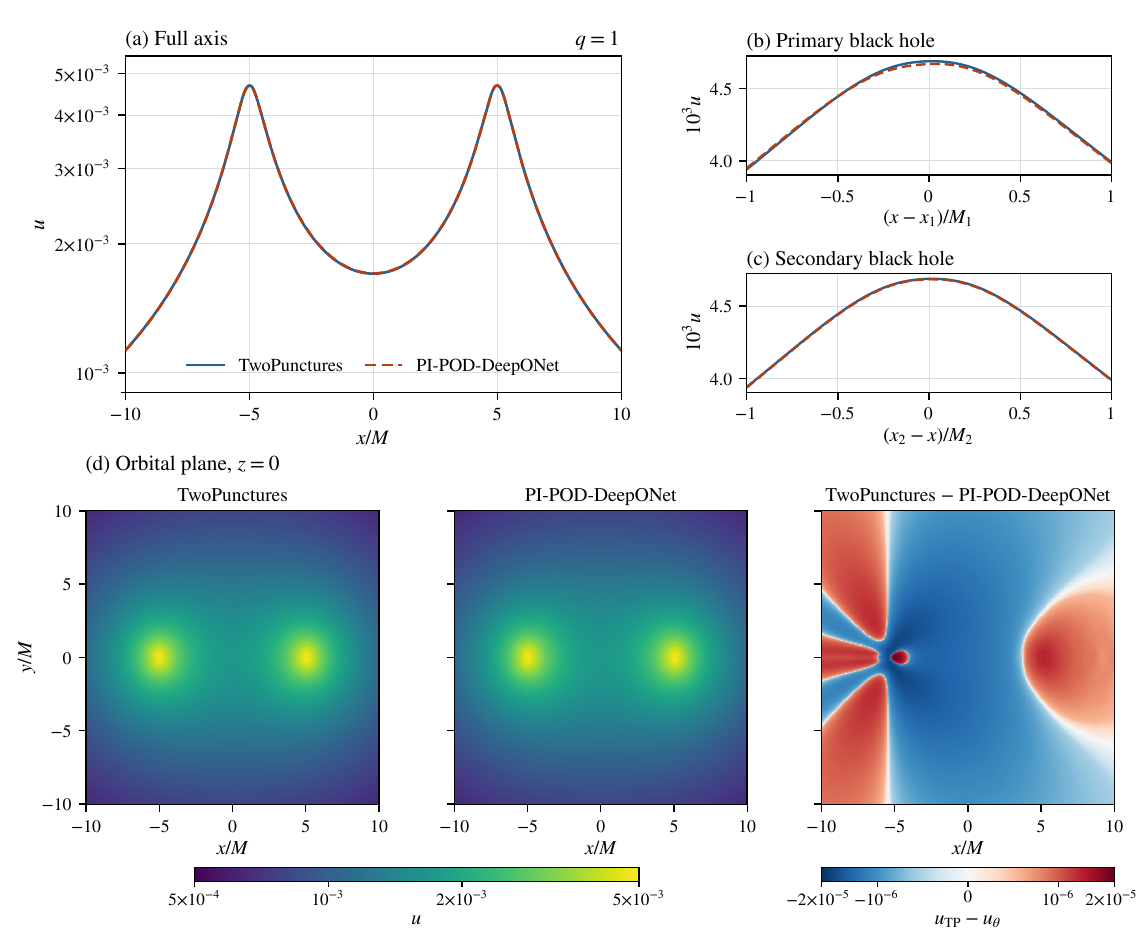}
\caption{Comparison between PI-POD-DeepONet and \texttt{TwoPunctures} for the equal-mass configuration $q = 1$. (a) Comparison of $u$ along the $x$-axis. (b) Zoomed-in view around the primary black hole. (c) Zoomed-in view around the secondary black hole. (d) The solutions on the $z = 0$ equatorial plane from \texttt{TwoPunctures} (left) and PI-POD-DeepONet (middle), together with their signed difference $u_{\mathrm{TP}} - u_\theta$ (right).}\label{fig:field_q1}
\end{figure*}

\subsection{Training method}
In physics-informed neural networks, network parameters are optimized by minimizing the residual of the PDE. In our previous work~\cite{Zhou:2026haz}, we adopted a standard $L_2$ loss together with a $\text{soft-}L_\infty$ loss. Here, we adopt a weighted $L_2$ loss. We multiply the residual by $\rho^2$ to regularize the coordinate factors in the Laplacian near the punctures and the $x$-axis, where $\rho = \sqrt{y^2 + z^2}$ is the cylindrical radius. The weighted residual takes the form
\begin{equation}
  \mathcal{R}(\mathbf{c}_\theta; q, \mathbf{x}) = \rho^2 R[u_\theta] = \rho^2 \left[\Delta u_\theta + \frac{1}{8}\psi^{-7}\bar{K}_{ij}\bar{K}^{ij}\right].
  \label{eq:precond_res}
\end{equation}

The magnitude of the constraint residual can vary by many orders of magnitude across different mass ratios. We therefore normalize the loss separately for each mass ratio. For each sampled mass ratio $q_\alpha$ ($\alpha = 1,\dots,N_q$) and set of collocation points $\{\mathbf{x}_{\alpha p}\}_{p=1}^{N_p}$, we compute the mean-square residual at $u = 0$,
\begin{equation}
  Z_\alpha = \frac{1}{N_p}\sum_{p=1}^{N_p} \mathcal{R}(\mathbf{0}; q_\alpha, \mathbf{x}_{\alpha p})^2.
  \label{eq:zero_rms}
\end{equation}

With this normalization, the weighted $L_2$ loss is written as
\begin{equation}
  \LP(\theta) = \frac{1}{N_q}\sum_{\alpha=1}^{N_q} \frac{1}{Z_\alpha} \left[\frac{1}{N_p}\sum_{p=1}^{N_p} \mathcal{R}\big(\mathbf{c}_\theta(q_\alpha); q_\alpha, \mathbf{x}_{\alpha p}\big)^2\right].
  \label{eq:p19_loss}
\end{equation}
We train the branch network $\mathbf{c}_\theta(q)$ by minimizing $\LP(\theta)$.

During the training process, since the POD modes $\phi_j$ are defined on the $(\widetilde{A}, \widetilde{B}, \varphi)$ grid, we expand each mode in the Chebyshev--Fourier spectral basis of \texttt{TwoPunctures} to compute $\Delta u_\theta$ in Eq.~\eqref{eq:precond_res} spectrally; the same expansion also allows evaluating $u_\theta$ at arbitrary spatial points directly. Meanwhile, the bare masses $m_1$ and $m_2$ in $\psi$ are determined from the target ADM masses $M_1$ and $M_2$ through~\cite{Ansorg:2004ds}
\begin{equation}
  M_n = m_n \left(1 + u_n + \frac{m_{n'}}{2d}\right),\qquad n' \neq n,
  \label{eq:adm_mass}
\end{equation}
where $d = \|\mathbf{x}_1 - \mathbf{x}_2\| = 10$ is the puncture separation and $u_n = u_\theta(q, \mathbf{x}_n)$. This coupled system is solved analytically for $m_1$ and $m_2$ at each training step.

\subsection{Strategy summary}

We summarize the architecture and training setup of our PI-POD-DeepONet in Fig.~\ref{fig:architecture}. The trainable branch network consists of $2$ hidden layers with $64$ neurons per layer, where each hidden neuron uses a sigmoid linear unit (SiLU) activation function~\cite{hendrycks2016gaussian,elfwing2018sigmoid}. In this work, the training range of the mass ratio is $1 \leq q \leq 2\times 10^4$, and we rescale $q$ to $2k - 1 \in (-1, 1]$ with $k = \sqrt{2/(1+q)}$ as the input to the branch network.

The network is trained for $600000$ steps using the adaptive moment estimation (Adam) optimizer~\cite{DBLP:journals/corr/KingmaB14} with a cosine learning-rate schedule decaying from $10^{-3}$ to $10^{-6}$. At the beginning of training, we sample $N_q = 64$ mass ratios by dividing $[\log 1, \log (2\times 10^4)]$ into $16$ equal intervals and drawing $4$ values uniformly from each interval. Meanwhile, we draw $N_p = 512$ spatial collocation points uniformly without replacement from the $180 \times 180 \times 12$ reference grid. Thereafter, both the mass ratios and the spatial collocation points are resampled every $100$ steps. To test robustness against network initialization, we train $5$ independent models with different random seeds.

In order to quantitatively evaluate accuracy, we compute the relative $L_2$ error (L2RE) of the predicted solution $u_\theta$ against the \texttt{TwoPunctures} reference solution $u_{\mathrm{TP}}$ directly on the spectral grid nodes of \texttt{TwoPunctures},
\begin{equation}
  \mathrm{L2RE}(q) = \sqrt{\frac{\sum_{i=1}^{N_{\mathrm{grid}}} |u_\theta(q, \mathbf{x}_i) - u_{\mathrm{TP}}(q, \mathbf{x}_i)|^2}{\sum_{i=1}^{N_{\mathrm{grid}}} |u_{\mathrm{TP}}(q, \mathbf{x}_i)|^2}},
  \label{eq:error_metric}
\end{equation}
where $N_{\mathrm{grid}}$ is the total number of spectral grid nodes for a given configuration.

\section{Results}\label{sec:results}
\subsection{Training and accuracy evaluation}
We train $5$ independent models with different random seeds on a single NVIDIA A100 GPU, with each model taking about $6.1$ minutes. The evolution of the normalized weighted $L_2$ loss $\LP(\theta)$ over $600000$ training steps is shown in Fig.~\ref{fig:training_and_errors}(a). The loss decreases rapidly in the early stage, slows down around $100000$ steps, and continues to decrease steadily thereafter, eventually reaching the $10^{-6}$ level with a narrow spread across all $5$ seeds.

\begin{table}[t]
\caption{Mass-ratio ranges, \texttt{TwoPunctures} grid resolutions, and per-case runtime ranges of the $200$ independent test configurations.}\label{tab:testset}
\centering
\begin{ruledtabular}
\begin{tabular}{llrr}
Mass-ratio range & Grid resolution & Cases & Runtime \\
\colrule
$1 < q < 10^3$ & $100{\times}100{\times}8$ & 69 & 8.7--13.3 min \\
$10^3 \leq q < 3 \times 10^3$ & $180{\times}180{\times}8$ & 23 & 45.7--54.0 min \\
$3 \times 10^3 \leq q < 2 \times 10^4$ & $320{\times}320{\times}8$ & 41 & 4.6--6.3 h \\
$2 \times 10^4 \leq q < 2 \times 10^5$ & $512{\times}512{\times}8$ & 25 & 0.9--1.3 d \\
$2 \times 10^5 \leq q < 2 \times 10^6$ & $800{\times}800{\times}8$ & 23 & 4.3--6.4 d \\
$2 \times 10^6 \leq q \leq 10^7$ & $1024{\times}1024{\times}8$ & 19 & 10.8--34.6 d \\
\colrule
Total & & 200 & \\
\end{tabular}
\end{ruledtabular}
\end{table}

\begin{figure*}[!t]
\centering
\includegraphics[trim=0 0 0 9bp,clip,width=0.85\textwidth]{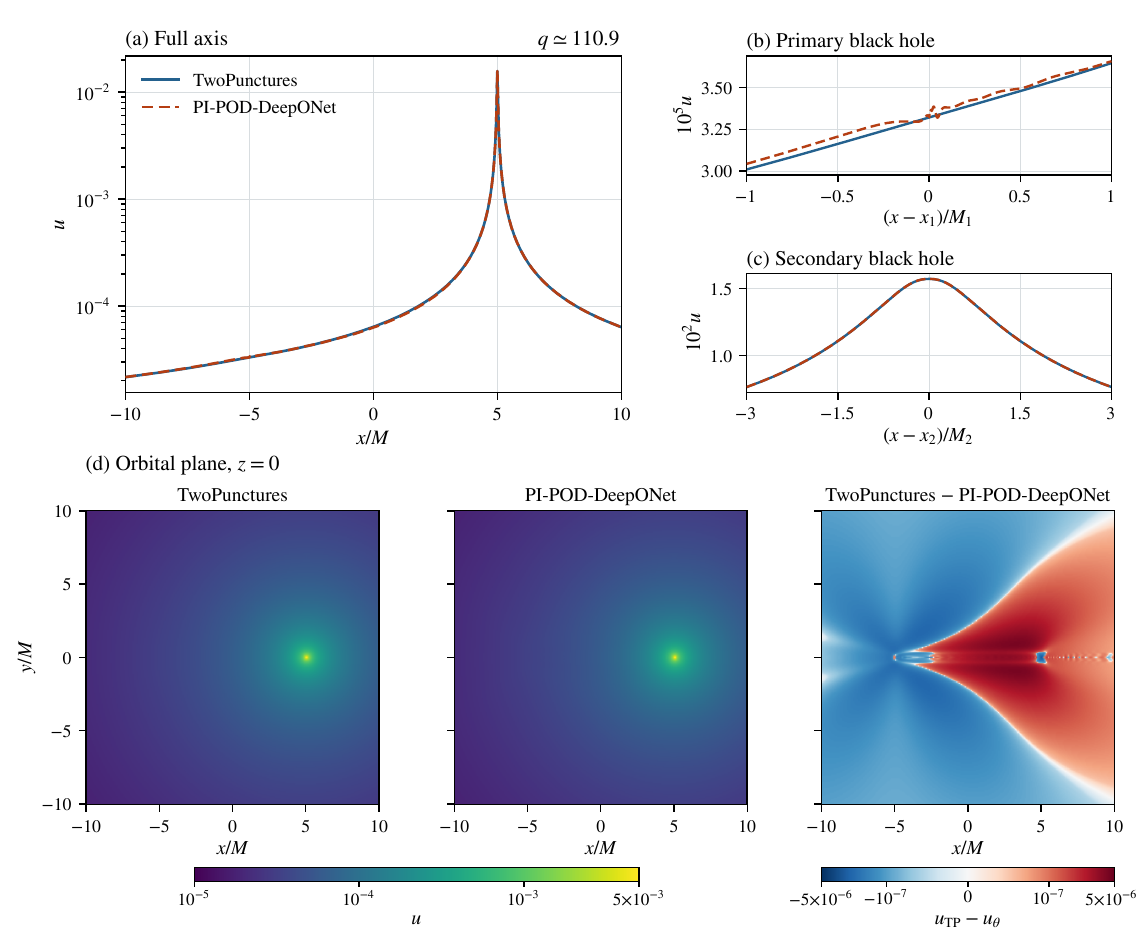}
\caption{Comparison between PI-POD-DeepONet and \texttt{TwoPunctures} for $q \simeq 110.9$. (a) Comparison of $u$ along the $x$-axis. (b) Zoomed-in view around the primary black hole. (c) Zoomed-in view around the secondary black hole. (d) The solutions on the $z = 0$ equatorial plane from \texttt{TwoPunctures} (left) and PI-POD-DeepONet (middle), together with their signed difference $u_{\mathrm{TP}} - u_\theta$ (right).}\label{fig:field_lowq}
\end{figure*}

We evaluate our $5$ trained models on a test set of $200$ configurations covering $1 < q \leq 10^7$, with 134 cases in the training range and 66 above the range. These $200$ mass ratios are chosen independently of both the $129$ snapshots used to construct the POD trunk and the mass ratios sampled during training. The mass-ratio ranges, \texttt{TwoPunctures} grid resolutions, and per-case runtimes of the $200$ test configurations are summarized in Table~\ref{tab:testset}. The resulting L2RE values are shown in Fig.~\ref{fig:training_and_errors}(b) and summarized in Table~\ref{tab:accuracy}. Across all $1000$ evaluations, $986$ cases are below $10^{-3}$, with a mean L2RE of $3.69 \times 10^{-4}$ and a worst-case L2RE of $3.51 \times 10^{-3}$ (at $q \simeq 1.005$). Across the $5$ independent runs, the standard deviation of the mean L2RE is $0.18 \times 10^{-4}$, indicating consistent performance across different random initializations.

\begin{table}[!tb]
\caption{L2RE of the predicted correction $u_\theta$ against \texttt{TwoPunctures} reference solutions at $600000$ steps across all $200$ independent test configurations for $5$ independent runs, with the mass ratio at which each maximum occurs shown in parentheses. The bottom row gives the mean $\pm$ sample \smash[b]{standard deviation (SD)} across the $5$ runs.}\label{tab:accuracy}
\centering
\small
\begin{ruledtabular}
\begin{tabular}{lrr}
Run & Mean ($10^{-4}$) & Max ($10^{-4}$) \\[1pt]
\colrule
Run 1 & 3.50 & 35.09 ($q \approx 1.005$) \\[1pt]
Run 2 & 3.72 & 21.13 ($q \approx 1.005$) \\[1pt]
Run 3 & 3.83 & 15.31 ($q \approx 1.005$) \\[1pt]
Run 4 & 3.90 & 24.81 ($q \approx 1.005$) \\[1pt]
Run 5 & 3.52 & 17.80 ($q \approx 1.005$) \\[1pt]
\colrule
Mean $\pm$ SD & $3.69 \pm 0.18$ & $22.83 \pm 7.73$ \\[1pt]
\end{tabular}
\end{ruledtabular}
\end{table}

\begin{figure*}[!t]
\centering
\includegraphics[trim=0 0 0 9bp,clip,width=0.85\textwidth]{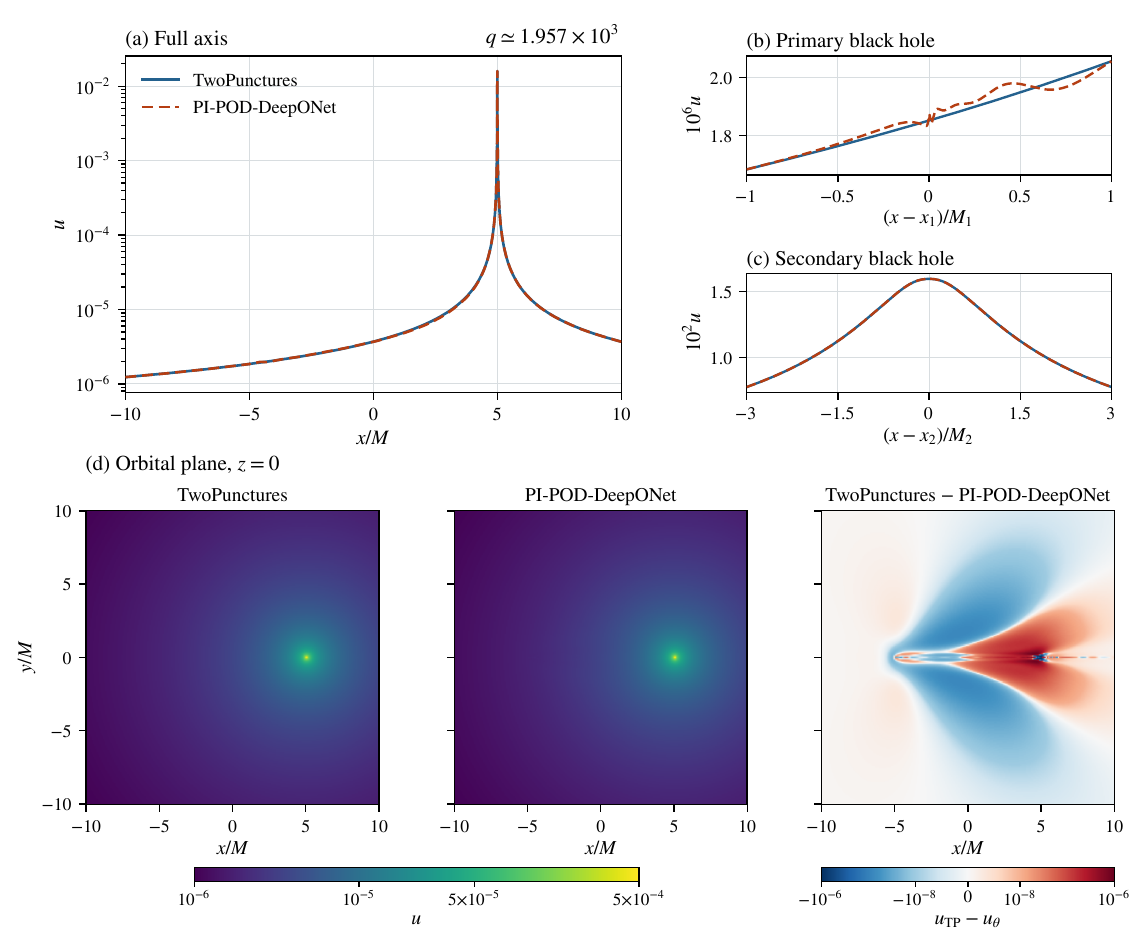}
\caption{Comparison between PI-POD-DeepONet and \texttt{TwoPunctures} for $q \simeq 1.957 \times 10^3$ (evaluated against a $180 \times 180 \times 8$ \texttt{TwoPunctures} reference solution). (a) Comparison of $u$ along the $x$-axis. (b) Zoomed-in view around the primary black hole. (c) Zoomed-in view around the secondary black hole. (d) The solutions on the $z = 0$ equatorial plane from \texttt{TwoPunctures} (left) and PI-POD-DeepONet (middle), together with their signed difference $u_{\mathrm{TP}} - u_\theta$ (right).}\label{fig:field_midq}
\end{figure*}

As shown in Fig.~\ref{fig:training_and_errors}(b), the L2RE remains
at the $10^{-4}$ level for most of the test configurations.

\begin{figure*}[!t]
\centering
\includegraphics[trim=0 0 0 9bp,clip,width=0.85\textwidth]{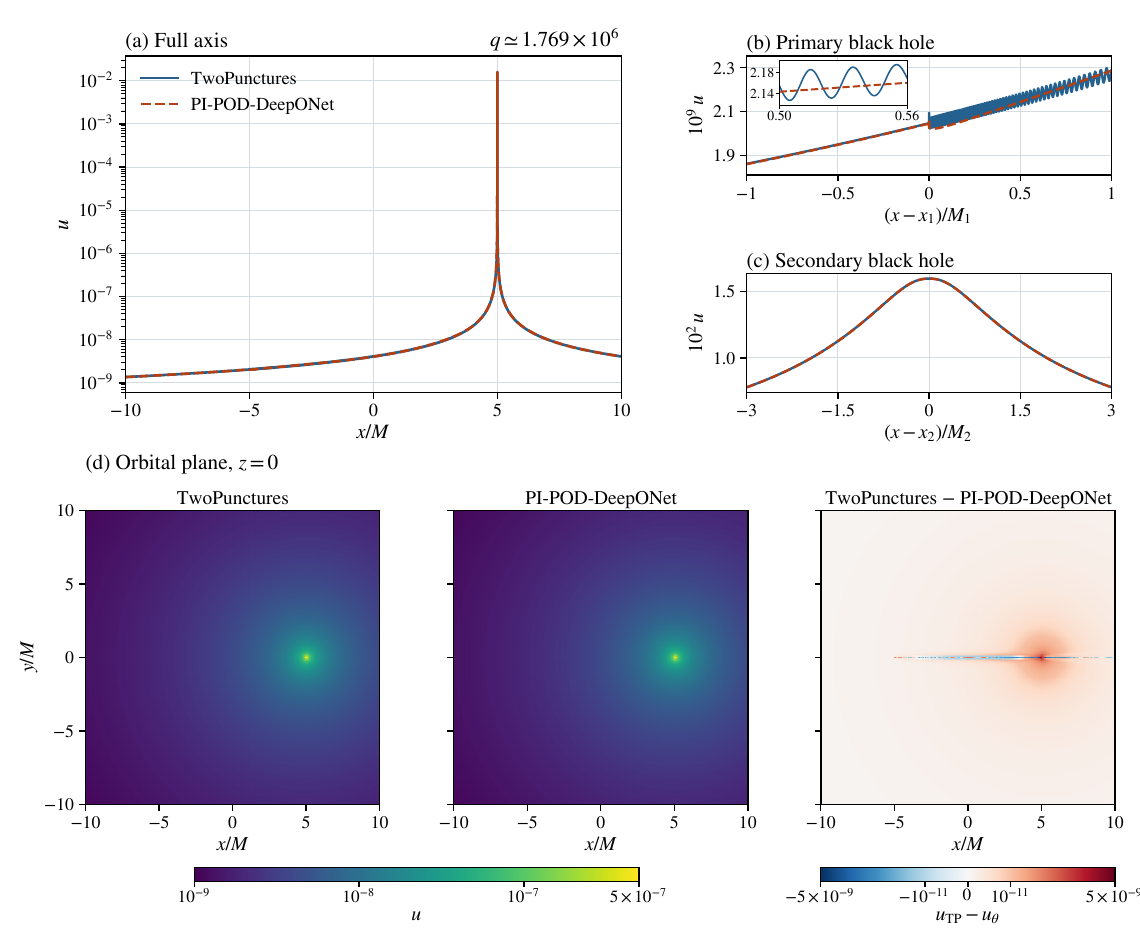}
\caption{Comparison between PI-POD-DeepONet and \texttt{TwoPunctures} for $q \simeq 1.769 \times 10^6$ (evaluated against an $800 \times 800 \times 8$ \texttt{TwoPunctures} reference solution). (a) Comparison of $u$ along the $x$-axis. (b) Zoomed-in view around the primary black hole. The inset shows the oscillations in the \texttt{TwoPunctures} interpolant over $0.50 \leq (x-x_1)/M_1 \leq 0.56$. (c) Zoomed-in view around the secondary black hole. (d) The solutions on the $z = 0$ equatorial plane from \texttt{TwoPunctures} (left) and PI-POD-DeepONet (middle), together with their signed difference $u_{\mathrm{TP}} - u_\theta$ (right).}\label{fig:field_highq}
\end{figure*}

\begin{figure*}[!t]
\centering
\includegraphics[trim=0 0 0 9bp,clip,width=0.81\textwidth]{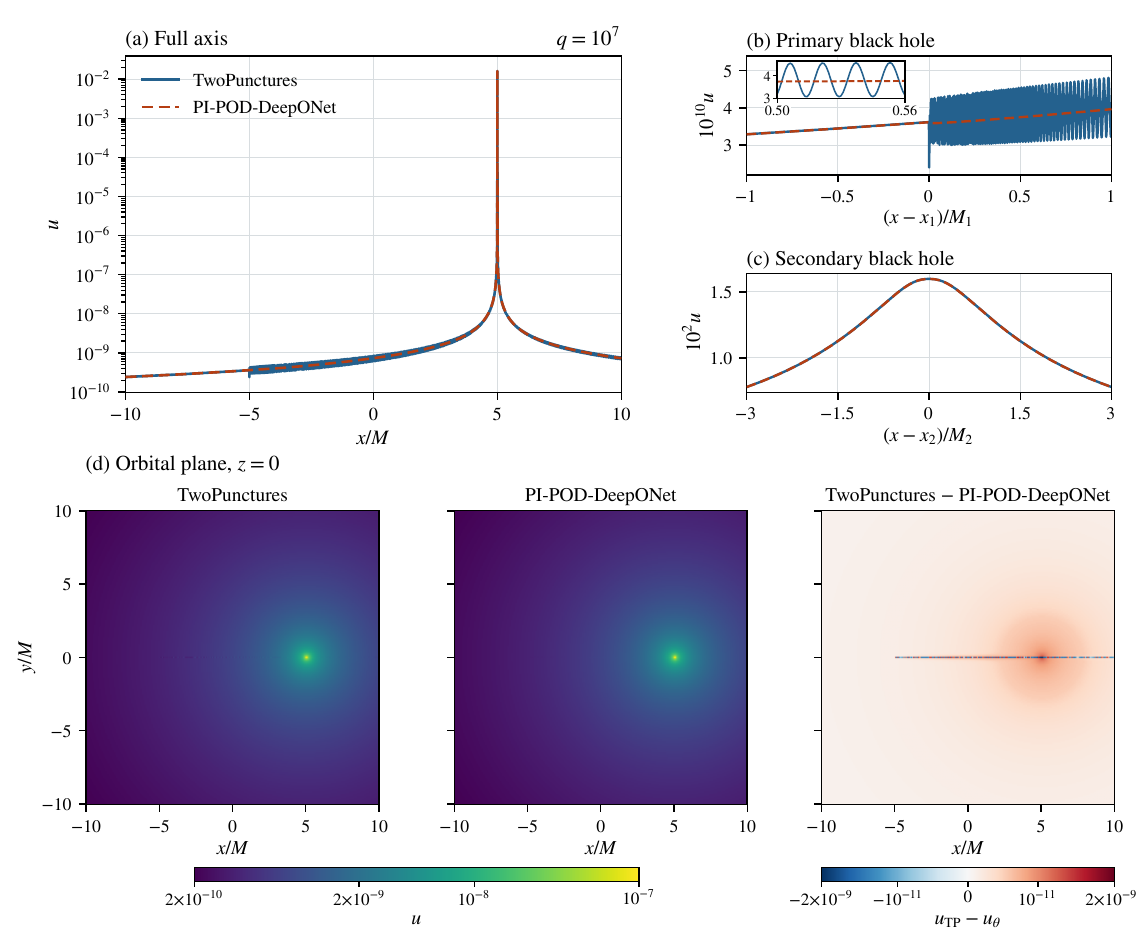}
\caption{Comparison between PI-POD-DeepONet and \texttt{TwoPunctures} for $q = 10^7$ (evaluated against a $1024 \times 1024 \times 8$ \texttt{TwoPunctures} reference solution). (a) Comparison of $u$ along the $x$-axis. (b) Zoomed-in view around the primary black hole, with the inset enlarging $0.50 \leq (x - x_1)/M_1 \leq 0.56$ to highlight the high-frequency spectral oscillation in the \texttt{TwoPunctures} interpolant. (c) Zoomed-in view around the secondary black hole. (d) The solutions on the $z = 0$ equatorial plane from \texttt{TwoPunctures} (left) and PI-POD-DeepONet (middle), together with their signed difference $u_{\mathrm{TP}} - u_\theta$ (right).}\label{fig:field_q1e7}
\end{figure*}

To examine the spatial accuracy of our predictions in detail, we compare one representative trained model (Run~5 in Table~\ref{tab:accuracy}) against \texttt{TwoPunctures} reference solutions at five mass ratios, which are $q = 1$, $q \simeq 110.9$, $q \simeq 1.957 \times 10^3$, $q \simeq 1.769 \times 10^6$, and $q = 10^7$, as shown in Figs.~\ref{fig:field_q1}--\ref{fig:field_q1e7}, respectively. Each figure shows the one-dimensional profile of $u$ along the full $x$-axis and around both punctures, together with the orbital-plane field $u$ and the difference $u_{\mathrm{TP}} - u_\theta$ at $z = 0$.

For the equal-mass binary $q = 1$, Fig.~\ref{fig:field_q1}(a) shows that the PI-POD-DeepONet prediction agrees very closely with \texttt{TwoPunctures} along the full $x$-axis, accurately reproducing the two symmetric peaks of $u$. Figures~\ref{fig:field_q1}(b) and~\ref{fig:field_q1}(c) confirm this close agreement in the zoomed-in regions around the primary and secondary black holes, respectively. In Fig.~\ref{fig:field_q1}(d), the predicted field on the $z = 0$ equatorial plane also matches the \texttt{TwoPunctures} reference solution closely, with the absolute difference $|u_{\mathrm{TP}} - u_\theta|$ remaining below $2.1 \times 10^{-5}$ throughout the plotted domain.

For the four unequal-mass cases in Figs.~\ref{fig:field_lowq}--\ref{fig:field_q1e7}, PI-POD-DeepONet continues to agree closely with \texttt{TwoPunctures} along the full $x$-axis and in the orbital plane. However, around the primary blackhole, where $u$ is orders of magnitude lower than near the secondary blackhole, the network prediction of $u$ is less accurate in this region, as seen in Figs.~\ref{fig:field_lowq}(b) and~\ref{fig:field_midq}(b).

In our test set, we first observe high-frequency oscillations in the \texttt{TwoPunctures} solution near the primary black hole at $q\simeq 1.60\times10^5$. We show two examples in the insets of Figs.~\ref{fig:field_highq}(b) and~\ref{fig:field_q1e7}(b). In both cases, our PI-POD-DeepONet predictions remain smooth and show no such oscillations over the same interval.

As shown in Table~\ref{tab:testset}, \texttt{TwoPunctures} already requires $10.8$--$34.6$ days per configuration at the current highest resolution, whereas training our PI-POD-DeepONet takes only about $6.1$ minutes per model over $1 \leq q \leq 2\times 10^4$.

\begin{figure*}[t]
\centering
\includegraphics[width=\textwidth]{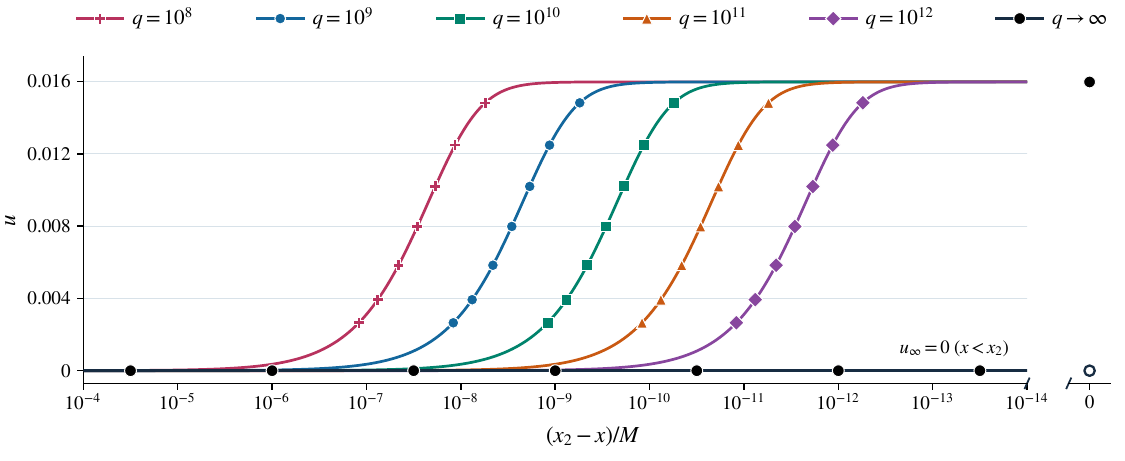}
\caption{Comparison of the PI-POD-DeepONet predictions (dots) with the asymptotic solution (solid lines) for $u$ along the $x$-axis near the secondary black hole ($x\leq x_2$). In the limit $q\to\infty$, the black dots lie on the line $u=0$ for $x<x_2$. The open circle marks the discontinuity at $x=x_2$.}\label{fig:asymptotic}

\end{figure*}

\subsection{\texorpdfstring{Comparison to the asymptotic solution as $q\to\infty$}{Comparison to the asymptotic solution as q tends to infinity}}\label{sec:asymptotic}

We next consider mass ratios beyond the range of our test set. Since we have no \texttt{TwoPunctures} reference solutions for these cases, we compare our predictions with the asymptotic solution obtained from Eq.~(73) of~\cite{Ansorg:2004ds}.

\begin{table}[!b]
\vspace{-10pt}
\caption{L2RE of the predicted $u$ against the asymptotic solution on the POD reference grid for the mass ratios shown in Fig.~\ref{fig:asymptotic}.}\label{tab:asymptotic}
\centering
\small
\begin{ruledtabular}
\begin{tabular}{@{\hspace{0.17\columnwidth}}cc@{\hspace{0.13\columnwidth}}}
$q$ & L2RE \\
\colrule
$10^8$ & $4.241\times10^{-4}$ \\
$10^9$ & $4.257\times10^{-4}$ \\
$10^{10}$ & $4.262\times10^{-4}$ \\
$10^{11}$ & $4.263\times10^{-4}$ \\
$10^{12}$ & $4.264\times10^{-4}$ \\
$\infty$ & $4.264\times10^{-4}$ \\
\end{tabular}
\end{ruledtabular}
\end{table}

Figure~\ref{fig:asymptotic} shows the predicted $u$ along the $x$-axis near the secondary black hole for five different mass ratios ranging from $10^8$ to $10^{12}$, as well as in the limit $q\to\infty$. For all five mass ratios, our predictions agree closely with the asymptotic approximations shown by the solid curves. As $q$ increases, the width of the peak decreases, while its height remains nearly unchanged. In the limit $q\to\infty$, the network predicts $u=0.015977$ at the secondary black hole, while the asymptotic solution gives $u=0.015982$. Table~\ref{tab:asymptotic} lists the corresponding L2RE values on the POD reference grid.

\section{Summary and Discussion}\label{sec:discussion}
In this work, we use PI-POD-DeepONet to solve the Hamiltonian constraint equation for spinless quasicircular BBH puncture initial data for all mass ratios. We train our network over the mass-ratio range $1\leq q\leq 2\times10^4$, test it at mass ratios up to $q=10^7$, and further examine its predictions in the $q\to\infty$ limit. Our results demonstrate that our PI-POD-DeepONet model can accurately generate BBH initial data across the full range from equal-mass to extreme-mass-ratio binaries.

To construct the trunk network from lower-mass-ratio \texttt{TwoPunctures} solutions, we introduce a mass-adapted coordinate transformation to alleviate the decrease in resolution around the secondary black hole as the mass ratio increases. We then rescale the field by an analytical amplitude factor that automatically enforces the $1/r$ falloff at spatial infinity, and apply SVD to compress $129$ lower-mass-ratio solutions into $47$ orthonormal POD modes. For the loss function, we introduce a weighted $L_2$ loss by multiplying the Hamiltonian constraint residual by $\rho^2$. We further normalize the loss separately for each mass ratio because the residual magnitude varies by many orders of magnitude across $q$. Across $200$ independent test configurations and $5$ runs, our trained models achieve an L2RE at the $10^{-4}$ level.

For mass ratios ranging from $10^8$ to $10^{12}$, as well as in the $q\to\infty$ limit, the L2RE with respect to the asymptotic solution remains at the $10^{-4}$ level on the POD reference grid.

For the computational cost, training each model on a single NVIDIA A100 GPU takes about $6.1$ minutes, whereas generating a single extreme-mass-ratio \texttt{TwoPunctures} solution requires $11$--$35$ days. Thus, our trained model provides a fast and efficient way to generate initial data across a wide range of mass ratios, achieving a dramatic speedup over traditional solvers.

Overall, our results show that PI-POD-DeepONet provides an accurate and efficient solver for spinless quasicircular BBH puncture initial data over the whole range of mass ratios. Our approach can be generalized to broader binary configurations by expanding the parameter space. In future work, we plan to extend this framework to spinning binaries with different separations, and more general orbital parameters.

\filbreak
\begin{acknowledgments}
In preparing this work, we used OpenAI Codex to assist with code development and programming, and we used Codex and Google Gemini to assist with manuscript preparation and editing. All scientific content, numerical calculations, and final text were verified by the authors. This work was supported in part by the National Key Research and Development Program of China Grant No. 2021YFC2203001 and in part by the NSFC (No.~12475046). FMH has been supported by the Deutsche Forschungsgemeinschaft (DFG) under Grant No.~406116891 within the Research Training Group RTG~2522/1. FMH also acknowledges support from the German Academic Exchange Service (DAAD) through a doctoral research scholarship.
\end{acknowledgments}

\bibliography{citations}

\end{document}